\documentclass[rapid]{JFM-FLM_Au}

\usepackage{amsmath}
\lefttitle{A. R. Khojasteh and others}
\righttitle{Start-up vortex at the edge of an accelerating disc}

\title{Start-up vortex at the edge of an accelerating disc}

\author{Ali~R.~Khojasteh\aff{1}, Edwin~Overmars\aff{1}, Thomas~Rockstroh\aff{2}, Alex~Nila\aff{3},
Willem~van~de~Water\aff{1} \and Jerry~Westerweel\aff{1}}

\affiliation{\aff{1}Laboratory for Aero- and Hydrodynamics, Delft
University of Technology, Delft, The Netherlands
\aff{2}LaVision GmbH, G\"ottingen, Germany
\aff{3}LaVision UK Ltd, Bicester, UK}

\corresau{Ali R. Khojasteh, \email{a.r.khojasteh@tudelft.nl}}

\begin{document}

\maketitle

\begin{abstract}
We investigate how a starting vortex ring forms behind a circular disc that accelerates from rest at constant jerk, i.e. the rate of change of acceleration. The start is therefore never impulsive. Vorticity shed from the edge of the disc rolls up over a finite time into a starting vortex ring. The formation number gives the travel at which the ring reaches its maximum circulation. It does not say how the ring stores this circulation. With three-dimensional Lagrangian particle tracking we follow the starting vortex in time and space for five jerk values. At the same instantaneous Reynolds number the circulation behind the disc differs between the jerk values. Scaled with the jerk, the motions follow the same path. The mean vorticity of the vortex core then follows nearly the same path for every jerk. The ring receives its circulation in two stages. In the first stage the mean vorticity of the core rises while the core remains thin. In the second stage the core grows at a nearly constant mean vorticity, much faster than viscous diffusion could widen it. Both stages come before pinch-off. We distinguish an advective and a diffusive flux of momentum, together with their Lagrangian barriers, known as Lagrangian coherent structures. Soon after the first stage the ring-to-disc ratio of the diffusive flux peaks and that of the advective flux settles on a plateau. The diffusive barrier wraps around the vortex core. The advective barrier encloses the disc and the ring as a single structure.
\end{abstract}

\section{Introduction}\label{sec:intro}

A circular disc that starts from rest sheds vorticity from its edge from the first instant of the motion. That vorticity rolls up over a finite time into a starting vortex ring behind the disc. We measure the motion by the travel in diameters, $t^{*}=L/D$, with $L$ the travel of the disc and $D$ its diameter. The vortex ring separates from the disc at a specific value of $t^{*}$, called the formation number. \citet{gharib1998} looked at a vortex ring that a piston pushes out of a nozzle. They found $t^{*}\approx4$. There $L$ is the stroke of the piston and $D$ the diameter of the nozzle. The formation number is the stroke ratio $L/D$ at which the circulation of the ring reaches its final value. Their values range from $t^{*}=3.6$ to $4.5$. The value depends on how the ring is generated. It changes when the piston accelerates and when the flow at the exit is not uniform \citep{rosenfeld1998,limbourgnedic2021}. The stroke ratio counts only the travel. The circulation delivered depends on how fast the fluid leaves the nozzle. In the slug model of \citet{gharib1998} the fluid leaves as a uniform slug at the speed of the piston $U_p$. The circulation delivered up to the time $t$ is then $\int_{0}^{t}U_p^{2}/2\,\mathrm{d}t$. Behind a body the ring forms at the edge. For an impulsively started circular plate, \citet{fernandorival2016} estimated pinch-off at $t^{*}\approx4.5$ at a Reynolds number of $5\times10^{4}$ and at $t^{*}\approx7$ at $3.5\times10^{5}$. Behind accelerated rectangular plates the vortex pinches off after about four \citep{reijtenbagh2026} to six \citep{grift2019} plate heights.
\citet{xu2015startup} computed the viscous start-up vortex at the edge of a two-dimensional plate whose speed grows as $t^{p}$, including the constant-jerk case $p=2$. Plotted against the travel of the plate, the size of the vortex did not depend on $p$. Neither the formation number nor the slug model describes how the ring stores the circulation it receives before pinch-off. Experiments on accelerating plates usually start the body at a constant acceleration
\citep{grahampittfordbabinsky2017,reijtenbagh2026}. The acceleration then jumps impulsively as a step function. In theory the
jerk is then infinite. In practice it is about 30~m~s$^{-3}$ \citep{reijtenbagh2026}, which is
two orders of magnitude above the jerk values of this study.

\looseness=-1 In this paper, we study the formation of the vortex ring behind the disc that continues to accelerate. The motion of the disc is set by its jerk $J$, i.e. the rate of change of its acceleration. Added mass is a general concept. It represents the fluid that must be accelerated with the moving body. An ideal impulsive start has infinite jerk and cannot be physically reached. Just after such a start the flow is potential flow, except in a thin vortical layer at the surface that satisfies the no-slip condition. The force on the body is then given by added mass \citep{grahampittfordbabinsky2017}. At a finite jerk the speed of the disc and its acceleration start at zero and grow smoothly. This allows us to observe how a starting vortex evolves in time and space.

The formation of the ring can be described by two contributing fluxes, one advective and one
diffusive. The viscous term of the momentum balance,
$\boldsymbol{h}=\nu\nabla^{2}\boldsymbol{u}$, is the net viscous
force per unit mass. It defines the diffusive momentum flux. We time-average this momentum flux along Lagrangian paths in the measured velocity field. Lagrangian particle
tracking returns the velocity and the material acceleration
$\boldsymbol{a}=D\boldsymbol{u}/Dt$ of each tracked particle. We build the advective flux in the same way on the velocity relative to
the disc, $\boldsymbol{u}-\boldsymbol{U}_b$ (\S\,\ref{sec:carriers}). We follow the fluxes and their barriers while the vortex ring forms. The ridges of these barrier fields mark Lagrangian coherent structures (LCS) of the two fluxes.

\looseness=-1 We measure the flow behind the disc at five values of the jerk. Vortex ring
formation appears to have two stages (\S\,\ref{sec:twostage}). The vortex ring first gains mean vorticity while the core is thin. The core then grows at a nearly constant mean vorticity. We compare the mean magnitude of each flux in the vortex ring with that in the fluid near the disc. We call this the ring-to-disc ratio of the flux. The ring-to-disc ratio of the diffusive flux
peaks soon after the second stage starts, and that of the advective flux settles on a
plateau at about the same time (\S\,\ref{sec:crossing}).

\section{Experiment}\label{sec:exp}

\begin{figure}
\centering
\includegraphics[width=0.75\textwidth]{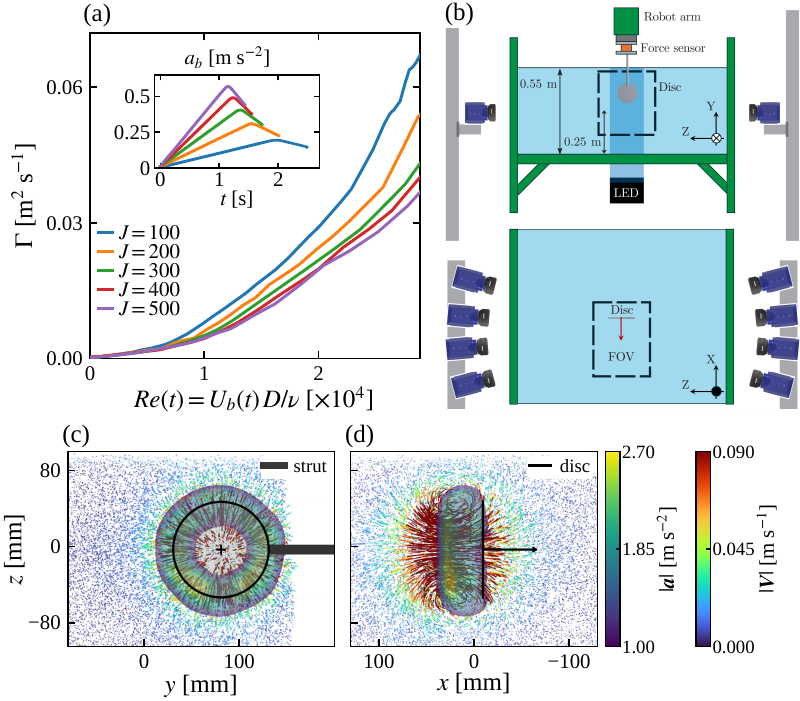}
\caption{(a) Circulation $\Gamma$ behind the disc against the instantaneous
Reynolds number $Re(t)=U_b(t)D/\nu$ for $J=100$ to 500~mm~s$^{-3}$. It is the azimuthal vorticity with the sign of the vortex
ring, integrated without a threshold over the meridional half plane behind the front face of the disc. The lines
are the mean over the repetitions. The inset shows the acceleration of the disc $a_b$ against $t$ over the measured duration. (b)
Set-up, with the field of view as a dashed box. (c,d) Lagrangian tracks coloured by $|\boldsymbol{V}|$ and the
iso-surface of the material acceleration coloured by $|\boldsymbol{a}|$ at $t^{*}\approx1$ for $J=100$~mm~s$^{-3}$, (c) along
the axis and (d) from the side.}
\label{fig:setup}
\end{figure}

\looseness=-1 A circular disc of radius $R=50$~mm is laser cut from a Plexiglas sheet of thickness 5~mm, which gives sharp edges. It is translated horizontally
through a water tank with its face normal to the direction of motion (figure~\ref{fig:setup}). A robotic
gantry moves it on a streamlined strut. The robot moves the disc over 1.6~m with the
magnitude of the jerk held at $J=100$, 200, 300, 400 or 500~mm~s$^{-3}$. While
the jerk is positive, the disc speed is $U_b=Jt^{2}/2$ and its travel
$L=Jt^{3}/6$. The robot encoder records the position every 2~ms. The speed $U_b(t)$ and the acceleration $a_b=\mathrm{d}U_b/\mathrm{d}t$
of the disc (inset of figure~\ref{fig:setup}a) are the smoothed time derivatives of that position. As in \S\,\ref{sec:intro}, $t^{*}=L/D$, with $D=2R$.
To keep the jerk constant, the robot switches from positive to negative jerk
at $t^{*}=4/3$, where the acceleration peaks. The disc continues to accelerate
up to $t^{*}=8$. We build an instantaneous Reynolds number on
the disc speed, $Re(t)=U_b(t)D/\nu$, with $\nu=1.004\times10^{-6}$~m$^{2}$~s$^{-1}$ the kinematic viscosity of water. It does not describe the flow appropriately. At a speed of 0.1~m~s$^{-1}$ the disc has travelled
about half a diameter at $J=100$~mm~s$^{-3}$. At $J=400$~mm~s$^{-3}$ it has travelled a quarter of a diameter.
Figure~\ref{fig:setup}(a) shows the circulation $\Gamma$ behind the disc against $Re(t)$. At the same $Re(t)$ the disc at $J=100$~mm~s$^{-3}$ carries
about 1.5 times the circulation at $J=500$~mm~s$^{-3}$. The repetitions for each jerk value differ by less than 6 per cent.
\citet{reijtenbagh2026} compared plates moved with zero, positive and negative jerk at an instant where
their speed and acceleration are the same. They found different flow fields. Their acceleration drag forces
differed by almost 20 per cent. For their plates they defined a Reynolds number on the acceleration. It stays
constant while the plate accelerates. We build the scales of our motion on the jerk. The motion has
the time scale $t_J=(D/J)^{1/3}$, the velocity scale $U_J=D/t_J$ and the Reynolds number
$U_JD/\nu$. Since $J$ is constant, all three are constant throughout the motion. While the jerk
is positive, the travel is $t^{*}=(t/t_J)^{3}/6$. All
jerks therefore reach the same travel at the same $t/t_J$ and at the same $U_b/U_J$. Scaled with the
jerk, the motions appear the same. They differ only in $U_JD/\nu$, by a factor of 1.7. Within the measured volume the Reynolds number $U_bD/\nu$ reaches 3.1 to $5.3\times10^{4}$. A direct numerical simulation of this three-dimensional flow at such a Reynolds number is hardly feasible. In \S\,\ref{sec:twostage} we return to the circulation of
figure~\ref{fig:setup}(a), expressed in these scales.

\looseness=-1 The flow is measured with Shake-The-Box Lagrangian
particle tracking \citep{schanz2016stb,khojasteh2021pof}. The volume is illuminated by an LED and
recorded by eight cameras (figure~\ref{fig:setup}b) at a frame rate of 200~Hz. Between two frames the particles move at most about 22 pixels. The water is seeded with particles of 100~$\mu$m diameter
and a density of 1.03~g~cm$^{-3}$. The field of view is
about $350\times300\times250$~mm$^{3}$ around the disc. No calibration plate
is used. Instead, the camera mapping is fitted to a marker that the robot
moves through the volume in place of the disc. The calibration and
the disc motion therefore share the identical coordinate system. The mapping is then refined by
volume self-calibration on the particle images. The velocity and the acceleration of each particle follow from a polynomial fitted along its track \citep{schanz2016stb}, as implemented in DaVis~11 (LaVision GmbH). We resample the tracer trajectories onto regular three-dimensional grids with a spacing of 2.9~mm, using the VIC method \citep{jeon2022vicsharp}. Each jerk value is recorded ten times except $J=500$~mm~s$^{-3}$, which is recorded twice. Each repetition gives about 160~GB of tracks and velocity fields. Processing one repetition takes about one day on a single GPU.

\section{Barriers and fluxes along Lagrangian paths}\label{sec:carriers}

The three-dimensional flow field of our experiments allows a description of the generation of vorticity by
the accelerating disc. For that we introduce two different fluxes and two barrier fields, one of each pertaining to advection and one to the
viscous diffusion of momentum.

We begin with the flow map $\boldsymbol{F}_{t_{0}}^{t}$ that maps the location of material points
$\boldsymbol{x}(t)$ that start at $\boldsymbol{x}_{0}$ at time $t_{0}$ and are carried by the velocity field
$\boldsymbol{u}(\boldsymbol{x},t)$,
\begin{equation}
\boldsymbol{x}(t)=\boldsymbol{F}_{t_{0}}^{t}(\boldsymbol{x}_{0})=\boldsymbol{x}_{0}+\int_{t_{0}}^{t}
\boldsymbol{u}(\boldsymbol{x}(t'),t')\,\mathrm{d}t'.
\label{eq:flowmap}
\end{equation}
Its gradient $\boldsymbol{M}_{t_{0}}^{t}=\boldsymbol{\nabla}\boldsymbol{F}_{t_{0}}^{t}$ describes the evolution of small
separations $\boldsymbol{\delta}$ between fluid parcels, $\boldsymbol{\delta}(t)=\boldsymbol{M}_{t_{0}}^{t}\,\boldsymbol{\delta}(t_{0})$.

We follow the flow over a time $T>0$ into the past. The largest
eigenvalue $\lambda_{3}$ of the right Cauchy--Green tensor $\boldsymbol{C}_{t_{0}}^{t_{0}-T}$ defines the
finite-time past Lyapunov field \citep{pierrehumbert1993},
\begin{equation}
\varLambda_{-T}(\boldsymbol{x}_{0},t_{0})=\frac{1}{2T}\ln\lambda_{3},
\qquad
\boldsymbol{C}_{t_{0}}^{t_{0}-T}=(\boldsymbol{M}_{t_{0}}^{t_{0}-T})^{\dagger}\boldsymbol{M}_{t_{0}}^{t_{0}-T},
\label{eq:ftle}
\end{equation}
with $\dagger$ the transpose. Ridge-like maxima of the field $\varLambda_{-T}$ mark barriers to the transport of fluid parcels
\citep{haller2020jfm}.

In the Navier--Stokes equations the viscous term, which describes the diffusive transport of momentum, is
$\boldsymbol{h}=\nu\nabla^{2}\boldsymbol{u}=-\nu\,\boldsymbol{\nabla}\times\boldsymbol{\omega}$,
with $\nu$ the kinematic viscosity and $\boldsymbol{\omega}=\boldsymbol{\nabla}\times\boldsymbol{u}$ the
vorticity. The Lagrangian flux $\boldsymbol{b}_{t_{0}}^{t}$ of $\boldsymbol{h}$ is built with a pull-back operator,
\begin{equation}
\boldsymbol{b}_{t_{0}}^{t}=\det[\boldsymbol{M}_{t_{0}}^{t}]\,[\boldsymbol{M}_{t_{0}}^{t}]^{-1}\,
\boldsymbol{h}(\boldsymbol{x}(t),t).
\label{eq:pullback}
\end{equation}
This operator expresses that both the surface area element and its normal evolve along a trajectory of a
fluid parcel \citep{gurtin2013}, so the flux of $\boldsymbol{b}_{t_{0}}^{t}$ through a material surface at $t_{0}$ equals the flux of
$\boldsymbol{h}$ through that surface at time $t$. In incompressible flow $\det[\boldsymbol{M}_{t_{0}}^{t}]=1$. The flux can be averaged over a Lagrangian path that lasts a time interval $T$ \citep{khojasteh2025prf},
\begin{equation}
\bar{\boldsymbol{b}}=\frac{1}{T}\int_{t_{0}-T}^{t_{0}}
\boldsymbol{b}_{t_{0}}^{t}\,\mathrm{d}t.
\label{eq:hflux}
\end{equation}
For incompressible flow, $\boldsymbol{h}$ vanishes in any region of
irrotational flow. So $\bar{\boldsymbol{b}}$ is concentrated mainly in the vortex ring
and the vortices shed from the disc.

Streamlines of the vector field $\bar{\boldsymbol{b}}$ are tangent to barriers of diffusive transport. The flux of $\bar{\boldsymbol{b}}$ through such a barrier is zero. The convergence or
divergence of these streamlines is characterised by the field $\varPsi_{-T}$ \citep{khojasteh2025prf}. Here we take it as the largest eigenvalue of the
symmetric part of the gradient of $\bar{\boldsymbol{b}}$, i.e.\ the fastest rate at which neighbouring streamlines of
$\bar{\boldsymbol{b}}$ move apart,
\begin{equation}
\varPsi_{-T}=\lambda_{\max}\bigl(\mathrm{sym}\,
\boldsymbol{\nabla}\bar{\boldsymbol{b}}\bigr).
\label{eq:psi}
\end{equation}
Local ridge-like maxima of this field signify barriers of diffusive momentum flux.

In summary, advective barriers are associated with ridge-like maxima of the Lyapunov field
$\varLambda_{-T}$, while diffusive barriers are formed by ridge-like maxima of the field $\varPsi_{-T}$. Notice
that all averages are done over the past Lagrangian evolution of the velocity field.

\begin{figure}
\centering
\includegraphics[width=\textwidth]{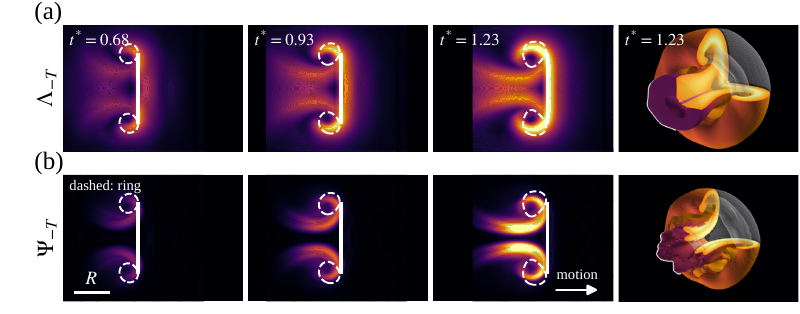}
\caption{Barrier fields at $J=300$~mm~s$^{-3}$ and $t^{*}=0.68$, 0.93 and 1.23, with the
disc (white bar) moving left to right. (a) The advective barrier $\varLambda_{-T}$. (b) The
diffusive barrier $\varPsi_{-T}$. The first three columns are azimuthally averaged. Each row is coloured from zero to
the 99.3rd percentile of its field over the three instants. The dashed circles mark the vortex ring. The rightmost
column shows both fields in three dimensions, with the quarter facing the viewer removed,
coloured by the distance behind the disc. The white line marks the edge of the tail.}
\label{fig:fields}
\end{figure}

To compare the vortex ring with the disc, we measure the two fluxes. A flux measurement should be objective,
which means that for a change of observer \citep{gurtin2013} it only rotates with the frame. The added velocity of
such a change has a zero Laplacian and no rate of strain, so $\bar{\boldsymbol{b}}$ only rotates and
$\varLambda_{-T}$ and $\varPsi_{-T}$ are unchanged. The added velocity enters the pull-back of $\boldsymbol{u}$, but it cancels in the
velocity relative to the disc. In the same way as the time-averaged diffusive flux $\bar{\boldsymbol{b}}$, we define an advective flux on this
relative velocity,
\begin{equation}
\bar{\boldsymbol{a}}=\frac{1}{T}\int_{t_{0}-T}^{t_{0}}
\det[\boldsymbol{M}_{t_{0}}^{t}]\,[\boldsymbol{M}_{t_{0}}^{t}]^{-1}\,
\bigl[\boldsymbol{u}(\boldsymbol{x}(t),t)-\boldsymbol{U}_{b}(t)\bigr]\,\mathrm{d}t.
\label{eq:carriers}
\end{equation}
Unlike the velocity field $\boldsymbol{u}(\boldsymbol{x},t)$, it is Lagrangian and follows the surface area element and its
normal. It is also taken relative to the disc, which moves with the velocity $\boldsymbol{U}_{b}(t)$ in the laboratory.
This velocity is the same at every point of the disc because the disc does not rotate. If the flow seen from the disc is
steady, $\bar{\boldsymbol{a}}$ is the relative velocity $\boldsymbol{u}-\boldsymbol{U}_{b}$ at $t_{0}$. The flux of $\bar{\boldsymbol{a}}$ through
a material surface is not fluid that crosses the surface. It is the
volume per unit time that the surface moves through relative to the disc,
averaged over the time interval $T$. Unlike $\varPsi_{-T}$, which is built from $\bar{\boldsymbol{b}}$, the field
$\varLambda_{-T}$ comes from the flow map alone and not from $\bar{\boldsymbol{a}}$. The field $\varLambda_{-T}$ based on the
velocity $\boldsymbol{u}$ or on the relative velocity $\boldsymbol{u}-\boldsymbol{U}_{b}$ is the same, because it
is objective. In \S\,\ref{sec:results} we characterise the evolution of the vorticity field around the disc in terms of the barrier fields
$\varLambda_{-T}$ and $\varPsi_{-T}$ and of the fluxes $\bar{\boldsymbol{b}}$ and $\bar{\boldsymbol{a}}$. All these Lagrangian quantities allow us to observe a spatially evolving vortex in time.

\begin{figure}
\centering
\includegraphics[width=\textwidth]{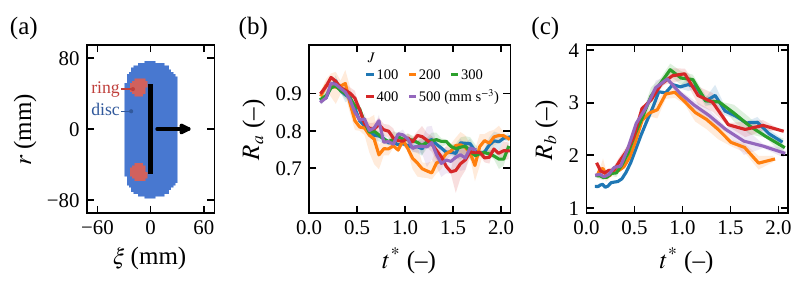}
\caption{(a) The ring region (red) and the disc region (blue) at
$t^{*}=0.59$ for $J=100$~mm~s$^{-3}$, azimuthally averaged. (b) The advective flux ratio $R_a$ and (c) the
diffusive flux ratio $R_b$ against $t^{*}$. In (a) $\xi$ is the axial distance ahead of the disc. The lines are the mean over the repetitions, and the bands span the
repetitions.}
\label{fig:ratio}
\end{figure}

Initial positions on a Cartesian grid around the disc, 2.5~mm apart, are
integrated backwards through the measured velocity with a fourth-order
Runge--Kutta step of 20~ms. The gradient $\boldsymbol{M}$ is taken by central
differences between neighbouring trajectories on that grid. The field $\boldsymbol{h}$ is built once per
snapshot from second differences of the measured velocity, smoothed
over one grid spacing. A wider smoothing
changes the magnitude of $\boldsymbol{h}$ by a factor of two. It changes the
ring-to-disc ratio of the diffusive flux (\S\,\ref{sec:crossing}) by only a tenth. We therefore report
ratios and shapes of $\bar{\boldsymbol{b}}$ and no absolute values.
The background flow drifted slowly, at 1.3 to 8.7~mm~s$^{-1}$, which we remove. The viscous term contains second derivatives
of the measured velocity, which make it noisy. However, an average over a path raises the
signal-to-noise ratio, as reported
for a turbulent jet by \citet{khojasteh2025prf}. This is why structures in figure~\ref{fig:fields} are well defined. For the barrier fields
of figure~\ref{fig:fields}, both ratios of figure~\ref{fig:ratio}
and the profiles of figure~\ref{fig:profiles}
we use an integration window of $T=t_J$.

\section{Results}\label{sec:results}

Figure~\ref{fig:fields} shows the two barriers at $J=300$~mm~s$^{-3}$. They show different aspects of the forming vortex ring. For the advective barrier the disc and the ring are a single structure. For the diffusive barrier the ring and the vorticity that feeds it form a structure of their own. The advective barrier $\varLambda_{-T}$ covers the front face of the disc, bends around its edge and continues into the wake. The diffusive barrier $\varPsi_{-T}$ of \eqref{eq:psi} is a sheet on each side of the axis. It leaves the disc edge, wraps around the vortex core and trails behind it. The rightmost column shows the same structures in three dimensions. Both have a mushroom shape that encircles the disc and the ring. The trail of the advective barrier is almost axisymmetric, while that of the diffusive barrier appears wavy around the axis. The barriers do not show how the transport is shared between the ring and the disc. For this we determine the fluxes in each region (\S\,\ref{sec:crossing}).

\subsection{Ring-to-disc ratios of the two fluxes}
\label{sec:crossing}

\looseness=-1 We compare two regions of the flow. One is the
fluid the disc pushes ahead of and around itself. The other is the
vortex ring behind it. Figure~\ref{fig:ratio}(a) shows the two regions, azimuthally
averaged. The ring region $\varOmega_{\mathrm{ring}}$ is the
vortex ring. We identify it with the $Q$ criterion \citep{hunt1988}.
Here $Q$
is the second invariant of the velocity gradient. It is positive where rotation
is stronger than strain. The threshold scales with the peak value of $Q$ at each instant. The region therefore follows the ring while it strengthens. The pattern does not depend on the choice of the threshold. The disc region $\varOmega_{\mathrm{disc}}$ is the fluid within
$R/2$ of the disc surface, without the ring region. The thin
shear layer shed from the edge, where $Q$ is close to zero, stays inside the
disc region. We compare the two regions through the mean magnitude of
each flux,
\begin{equation}
R_{a}=\frac{\langle|\bar{\boldsymbol{a}}|\rangle_{\mathrm{ring}}}
{\langle|\bar{\boldsymbol{a}}|\rangle_{\mathrm{disc}}},
\qquad
R_{b}=\frac{\langle|\bar{\boldsymbol{b}}|\rangle_{\mathrm{ring}}}
{\langle|\bar{\boldsymbol{b}}|\rangle_{\mathrm{disc}}},
\qquad
\langle f\rangle_{\varOmega}=\frac{1}{|\varOmega|}\int_{\varOmega}
f\,\mathrm{d}V.
\label{eq:ratios}
\end{equation}
We call $R_{a}$ the advective flux ratio and $R_{b}$ the diffusive flux ratio. Both ratios are computed over the
same two regions, shown in figure~\ref{fig:ratio}(a).

Figure~\ref{fig:ratio} shows that the diffusive flux ratio rises, passes
through a maximum at $t^{*}\approx1$ and falls by 31 to 43 per
cent by $t^{*}=2.1$. At about the same
travel the diffusive transport in the ring peaks, while that in the disc region
keeps growing. For every value of the integration time $T$, $R_b$ passes a maximum and then falls by at least 30 per
cent of its maximum.

The advective flux ratio settles on a plateau from $t^{*}\approx1$, shortly after the end of the first
stage of formation, which we describe in \S\,\ref{sec:twostage} (figure~\ref{fig:ratio}b). To test the sensitivity of the ratios, we vary the disc region. Taking it within 20 or 30~mm
of the disc surface, instead of $R/2=25$~mm, shifts $R_{a}$ by up to 0.1 and $R_{b}$ by up to 0.5. Varying the disc region does not significantly change
the pattern. The diffusive flux ratio $R_b$ always appears to peak, and the advective flux ratio $R_a$ always settles on a plateau.

The two ratios differ because the two fluxes are defined differently. The
viscous term $-\nu\boldsymbol{\nabla}\times\boldsymbol{\omega}$ is zero
wherever there is no vorticity, so the diffusive flux ratio compares
the vorticity of the ring with that at the disc surface and in the shear
layer shed from the edge. The advective flux also holds the irrotational motion that the ring
and the disc induce in both regions.

\begin{figure}
\centering
\includegraphics[width=0.85\textwidth]{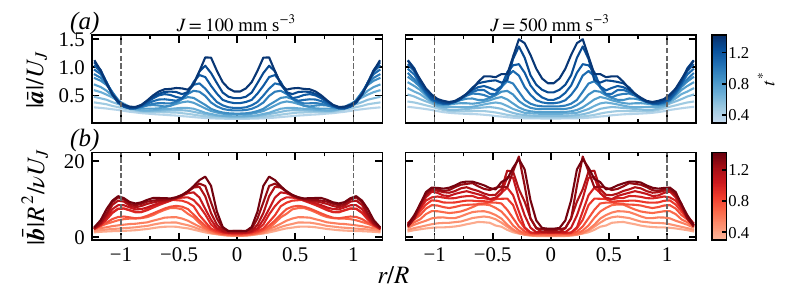}
\caption{Radial profiles of (a) the advective and (b) the diffusive flux behind the disc,
in units of $U_J$ and $\nu U_J/R^{2}$. The lines are the mean over the repetitions. The colour darkens with the travel $t^{*}$, from 0.38 to 1.38, and the dashed lines mark
the disc edge. The jerk values in between follow the trend.}
\label{fig:profiles}
\end{figure}

Figure~\ref{fig:profiles} shows radial profiles of
$|\bar{\boldsymbol{a}}|$ and $|\bar{\boldsymbol{b}}|$ for $J=100$ and
500~mm~s$^{-3}$, averaged azimuthally and over the 40~mm behind the disc. The
advective flux of the velocity relative to the disc, $\boldsymbol{u}-\boldsymbol{U}_b$, has a double peak around the
disc centreline ($r/R=0$). The diffusive flux is almost zero at the
centreline. It also has a double peak, at $r/R\approx0.25$ to 0.65.
This double peak grows in time and moves towards the axis. It also has a local
maximum at $r/R\approx1$, where the disc edge sheds vorticity into the
ring. At the same radius the advective flux is almost at a local
minimum. The two fluxes appear to be complementary to each other. Where one is at a minimum, the other is at a maximum. The inner peaks of the diffusive flux lie on
the trailing sheets of $\varPsi_{-T}$ in figure~\ref{fig:fields}.

\subsection{Two stages of formation}\label{sec:twostage}

The circulation of the vortex ring is the product of two terms,
$\Gamma=\bar{\omega}A$. Here $A$ is the area of the cross-section of the
vortex ring and $\bar{\omega}$ is its mean vorticity.
A larger circulation therefore needs a larger mean vorticity, a larger rotational area, or
both. In this section, we measure how each changes while the
ring forms.

We measure the vortex ring in the same ring region as in \S\,\ref{sec:crossing}. Its cross-section is the red region of figure~\ref{fig:ratio}(a). By Stokes' theorem, the circulation of the vortex ring equals the integral of the vorticity over a cut through the vortex ring. The half-plane through the axis at the azimuth $\theta$ cuts the vortex ring in the surface $S(\theta)$. Its circulation is $\Gamma(\theta)=\int_{S(\theta)}\omega_\theta\,\mathrm{d}S$ and its area is $A(\theta)=\int_{S(\theta)}\mathrm{d}S$, with $\omega_\theta$ the azimuthal vorticity. The measurement is volumetric, so $\Gamma(\theta)$ and $A(\theta)$ are known at every azimuth. We average them over $\theta$. Since $\mathrm{d}V=r\,\mathrm{d}\theta\,\mathrm{d}S$, the averages are
integrals over the volume of the vortex ring,
\begin{equation}
\Gamma=\frac{1}{2\pi}\int_{0}^{2\pi}\Gamma(\theta)\,\mathrm{d}\theta
=\int_{\varOmega_{\mathrm{ring}}}\frac{\omega_\theta}{2\pi r}\,\mathrm{d}V,
\qquad
A=\frac{1}{2\pi}\int_{0}^{2\pi}A(\theta)\,\mathrm{d}\theta
=\int_{\varOmega_{\mathrm{ring}}}\frac{\mathrm{d}V}{2\pi r}.
\label{eq:coremeasures}
\end{equation}
The core radius of
the vortex ring is $r_c=\sqrt{A/\pi}$, the radius of a circle with the same
area. We scale it with the radius of the ring $R_r$, the distance from
the axis to the vortex ring core.
At $t^{*}\approx1$ the core of the vortex ring is located about $0.22 D$ behind
the back face of the disc. Over the whole record the radius of the ring $R_r$ stays within 10 per cent of the disc radius $R$ (figure~\ref{fig:setup}c,d).

\begin{figure}
\centering
\includegraphics[width=0.74\textwidth]{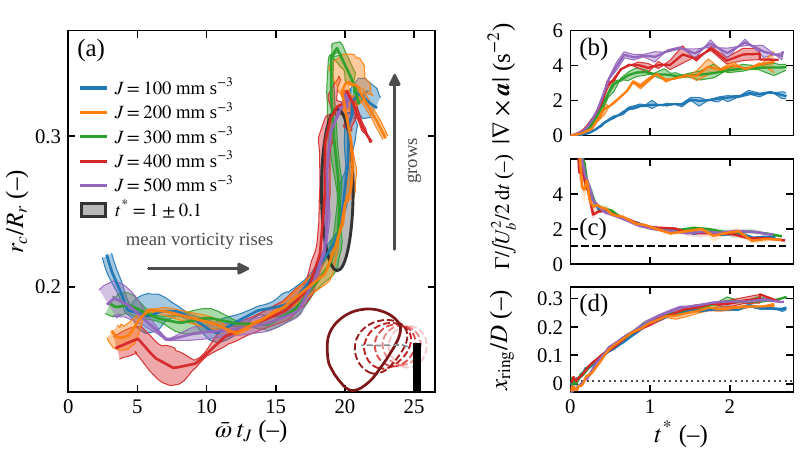}
\caption{(a) Core radius $r_c$ of the vortex ring, scaled with the ring radius $R_r$,
against its mean vorticity $\bar{\omega}t_J$. The grey ellipse holds the mean paths at $t^{*}=1\pm0.1$, where
$R_b$ has its maximum and $R_a$ is on its plateau (figure~\ref{fig:ratio}). The inset is the time evolution of
the ring at $J=400$~mm~s$^{-3}$. (b) $|\boldsymbol{\nabla}\times\boldsymbol{a}|$ averaged over the vortex ring.
(c) Circulation $\Gamma$ of the vortex ring, scaled with the circulation of the slug model (dashed line). (d) Position of the
vortex ring behind the back face of the disc. The dotted line marks where the ring starts. In every panel the
lines are the mean over the repetitions, and the shading spans the repetitions.}
\label{fig:twostage}
\end{figure}

Figure~\ref{fig:twostage}(a) shows the core radius of the vortex ring against
its mean vorticity. It illustrates how a starting vortex receives circulation. Time increases along each path. A path starts once nine tenths of the
vorticity in the detected region has the sign of the vortex ring. In
the first stage the mean vorticity rises steeply and the core radius barely
changes. In the second stage the mean vorticity stays nearly constant while the core grows, so its cross-section $A$ increases. For all five jerk values the first stage ends before
$t^{*}\approx1$, when the mean vorticity reaches nine tenths of
its average over $t^{*}=1.0$ to 4/3. This is before the jerk changes sign at
$t^{*}=4/3$ (\S\,\ref{sec:exp}). It is important to note that the sign change of $J$ therefore does not cause the transition. Whether another motion gives the
transition at the same travel is currently an open question. In the grey ellipse, where $R_b$ has its maximum and $R_a$ is on its plateau (figure~\ref{fig:ratio}), the
core grows at a nearly constant mean vorticity.
A vortex core that spreads by viscous diffusion alone widens as $\sqrt{4\nu t}$ \citep{batchelor1967}. In
the measurement $r_c$ grows from about 10 to 16~mm in 0.3 to 0.4~s. Over this time $\sqrt{4\nu t}$ is only about 1~mm.

The VIC reconstruction of \S\,\ref{sec:exp} smooths the thin vortex ring early in
formation. We also measured the vortex ring on the tracks themselves for $J=100$~mm~s$^{-3}$ (not shown). It shows
the same two stages. It is thinner, and the first stage ends earlier.

From $t^{*}\approx1$ the mean vorticity of the vortex ring settles at $\bar{\omega}t_J\approx20$ for all five
jerk values (see the grey ellipse in figure~\ref{fig:twostage}a). The jerk values give the same level within about
5 per cent of their mean. With thresholds of 10 to 50 per cent of the peak of $Q$ this level goes from about 18 to 23. The pattern does not change.

\looseness=-1 We measure the timing of formation in the travel $t^{*}$. At the same $t^{*}$ all
jerks have the same $t/t_J$ and $U_b/U_J$ (\S\,\ref{sec:exp}). Formation ends at pinch-off, when the ring
detaches from the disc. The disc leaves the measured volume after a
travel of about three diameters. At that time the vortex ring remains attached to the disc
edge by its shear layer. Both stages and
the maximum of $R_b$ identified in \S\,\ref{sec:crossing} therefore happen before pinch-off. The formation numbers of \S\,\ref{sec:intro} all exceed this travel. Detachment is therefore outside the scope of this paper.

We now ask whether the two stages also occur in the measured material acceleration. Unlike the fluxes, the material acceleration
is taken without an integration time $T$. We find that the measured material acceleration shows the same transition. The curl
of the momentum balance for incompressible flow,
$\boldsymbol{a}=-\boldsymbol{\nabla}p/\rho+\nu\nabla^{2}\boldsymbol{u}$, removes the pressure,
\begin{equation}
\boldsymbol{\nabla}\times\boldsymbol{a} = \nu\,\nabla^{2}\boldsymbol{\omega}.
\label{eq:curla}
\end{equation}
\looseness=-1 For the ground truth flow field, the curl of the material acceleration is therefore
the viscous term of the vorticity equation and the curl of $\boldsymbol{h}$ of \S\,\ref{sec:carriers}. On the measured flow field it is affected by noise, and the fields are too sparse in space to resolve it. We therefore consider only how it changes with time. Figure~\ref{fig:twostage}(b)
shows its magnitude averaged over the vortex ring. It grows sharply before $t^{*}\approx1$, in the
first stage. After $t^{*}\approx1$ the growth slows down to nearly a plateau. The position of the vortex ring with respect to the disc follows a similar pattern (figure~\ref{fig:twostage}d). The vortex ring forms at the disc edge and moves back through the plane of the disc while it is fed. Up to $t^{*}\approx1$ it moves back by about $0.2D$. After $t^{*}\approx1$ it slows down. It moves back by less than $0.1D$ over the next diameter of travel.

\looseness=-1 Figure~\ref{fig:twostage}(c) compares the circulation of the vortex ring with that of the slug model of
\citet{gharib1998}, introduced in \S\,\ref{sec:intro}. We use the speed of the disc $U_b$ in place of the speed of the piston $U_p$.
For figure~\ref{fig:twostage}(c) we use the same $Q$ threshold as in \S\,\ref{sec:crossing}. The
vortex ring is the connected region above the threshold that includes its core.

\looseness=-1 At $t^{*}=1$ the starting vortex ring holds about 2.1 times the circulation given by the slug model
for all jerks (dashed line in figure~\ref{fig:twostage}c). Relative to the disc, the fluid passes the edge faster than $U_b$. The slug
model therefore underestimates the circulation shed at the edge. Up to $t^{*}\approx1$ the ratio drops steeply. After that it continues to drop, although much more slowly, to nearly a plateau. The change happens at $t^{*}\approx1$, where the mean
vorticity stops rising in figure~\ref{fig:twostage}(a). In figure~\ref{fig:setup}(a) the circulation differs between the jerks at the same $Re(t)$. At the same travel $t^{*}=1$ the circulation of the vortex ring over
the slug model agrees between the jerks within 3 per cent. The instantaneous Reynolds number does not describe the flow around an
accelerating disc. Instead, the jerk and the travel appear to do so.

After $t^{*}\approx1$ the vortex ring gains circulation at about 1.35 times $U_b^{2}/2$ on average. Its mean
vorticity stays nearly constant (figure~\ref{fig:twostage}a). Since $\Gamma=\bar{\omega}A$, the added circulation must then come with a larger area $A$. The core therefore grows.

\section{Concluding remarks}\label{sec:conclusions}

A vortex ring that forms behind an accelerating disc gathers its circulation in two stages. It first gains mean vorticity while the core remains thin. The core then grows while the mean vorticity remains nearly constant. Both stages scale with the rate of change of acceleration, i.e. the jerk. For every jerk the first stage ends before a travel of about one diameter. Scaled with the time scale of the jerk, the mean vorticity of the growing core is then nearly the same, $\bar{\omega}t_J\approx20$.

In the velocity fields reconstructed from the tracks, the ring-to-disc ratio of the diffusive flux peaks soon after the core starts to grow. We can interpret figure~\ref{fig:ratio} in terms of the two stages.
The diffusive flux is built on the viscous term
$\boldsymbol{h}=\nu\nabla^{2}\boldsymbol{u}=-\nu\boldsymbol{\nabla}\times\boldsymbol{\omega}$ (\S\,\ref{sec:carriers}). Its size is set by
the spatial gradient of the vorticity. Across the vortex core the vorticity
drops from about $\bar{\omega}$ to zero over a distance of about $r_c$, so $|\boldsymbol{h}|\sim\nu\bar{\omega}/r_c$. In the first stage
$\bar{\omega}$ rises at a nearly constant $r_c$. So $|\boldsymbol{h}|$ in the ring grows faster than $|\boldsymbol{h}|$ around
the disc, and $R_b$ rises. In
the second stage $\bar{\omega}$ stays nearly constant while $r_c$ grows, so $|\boldsymbol{h}|$ drops in the
ring. Around the disc $|\boldsymbol{h}|$ keeps growing, because the accelerating disc keeps producing stronger
vorticity at its surface and edge. So $R_b$ drops. The
advective flux ratio stays on its plateau, although the ring region approximately doubles in volume. The two fluxes appear to be complementary to each other. Where one is at a minimum, the other is at a maximum.

\begin{bmhead}[Funding.]
This work is part of the `ImpulsiveFlows' project that has received funding from the European
Research Council (ERC) under the EU Horizon 2020 programme (grant no. 884778).
\end{bmhead}

\begin{bmhead}[Declaration of interests.]
The authors report no conflict of interest.
\end{bmhead}

\begin{bmhead}[Data availability statement.]
The data that support the findings of this study are available from the
corresponding author upon reasonable request.
\end{bmhead}

\end{document}